\documentclass{article}
\usepackage[T1]{fontenc}
\usepackage{microtype,graphicx,booktabs}
\usepackage[hyperfootnotes=false]{hyperref}

\usepackage[preprint]{icml2027}
\usepackage{amsmath,amssymb,amsthm}

\usepackage{tikz}
\usetikzlibrary{arrows.meta,shapes.geometric}
\definecolor{vcgBidderFill}{RGB}{244,243,250}
\tikzset{
  vcg advertiser/.style={ellipse,draw=black!85,fill=vcgBidderFill,
    line width=.55pt,inner xsep=4pt,inner ysep=2pt,minimum width=1.0cm,
    minimum height=.60cm},
  vcg products/.style={rectangle,rounded corners=1pt,draw=black!80,
    fill=black!2,line width=.5pt,align=center,inner sep=2.7pt,
    minimum width=1.95cm,minimum height=.77cm},
  vcg owns/.style={-{Stealth[length=1.7mm,width=1.2mm]},draw=black!80,line width=.55pt},
  vcg read/.style={vcg owns,dash pattern=on 3pt off 1.7pt},
  vcg amount/.style={midway,fill=white,inner sep=1.8pt}
}

\newtheorem{theorem}{Theorem}[section]
\newtheorem{lemma}[theorem]{Lemma}
\newtheorem{proposition}[theorem]{Proposition}
\theoremstyle{definition}
\newtheorem{definition}[theorem]{Definition}
\newcommand{\PPAD}{\mathsf{PPAD}}

\newcommand{\poly}{\operatorname{poly}}

\newcommand{\clip}{\operatorname{clip}}
\newcommand{\eps}{\varepsilon}

\newcommand{\botv}{\bot}

\newcommand{\para}[1]{\par\addvspace{.5\baselineskip}\noindent\textbf{#1}\enspace\ignorespaces}

\newcounter{algline}
\newcommand{\algstep}[2][0]{%
  \par\stepcounter{algline}\noindent
  \hangindent=\dimexpr 2em+#1em\relax
  \makebox[2em][r]{\footnotesize\arabic{algline}:\enspace}%
  \hspace*{#1em}#2\par}
\newcommand{\algphase}[1]{%
  \vspace{.5\baselineskip}\algstep{\textbf{#1}}\vspace{.5\baselineskip}}

\icmltitlerunning{Computing Autobidding Equilibria in VCG Auctions}
\begin{document}
\renewcommand{\today}{December 28, 2026}
\hypersetup{pdfsubject={Preprint},pdfauthor={Yiyang Huang, Zhengyang Liu, Yonglei Yan, Zihe Wang},pdftitle={Computing Autobidding Equilibria in VCG Auctions}}
\twocolumn[
\icmltitle{Computing Autobidding Equilibria in VCG Auctions}
\begin{icmlauthorlist}
  \icmlauthor{Yiyang Huang}{bit}
  \icmlauthor{Zhengyang Liu}{bit}
  \icmlauthor{Yonglei Yan}{bit}
  \icmlauthor{Zihe Wang}{ruc}
\end{icmlauthorlist}
\icmlaffiliation{bit}{Beijing Institute of Technology, Beijing, China}
\icmlaffiliation{ruc}{Renmin University of China, Beijing, China}
\icmlcorrespondingauthor{Zhengyang Liu}{zhengyang@bit.edu.cn}
\icmlkeywords{Autobidding, sponsored shopping, VCG auctions, return on investment, parameterized complexity, PPAD}
\vskip 0.3in
]
\printAffiliationsAndNotice{}

\begin{abstract}
Online retailers bid for display slots in sponsored shopping auctions. In this paper, we study Vickrey--Clarke--Groves (VCG) auctions with one bid multiplier and one return-on-investment (ROI) target per retailer. In particular, we show that computing an exact equilibrium is PPAD-hard, and if we relax only the spending floor, computing an $\varepsilon$-approximate equilibrium is PPAD-complete for every fixed rational $0 < \varepsilon < 1$. To complement these hardness results, we give a fixed-parameter tractable (FPT) algorithm that, given $K$ positive-click slots and input length $L$, computes an exact equilibrium in $(K + 1)^{O(K)} \operatorname{poly}(L)$ time using at most $K$ catalogs and one outside bid.
\end{abstract}

\section{Introduction}\label{sec:intro}

Online retailers often bid for several products in one sponsored shopping auction. An autobidder scales these products' values by one multiplier to meet a shared ROI target~\citep{aggarwal,dlpst}. When the ROI target is normalized to one, expected payment cannot exceed expected value. If expected payment is strictly below expected value, the multiplier must be at its cap in equilibrium. Both expectations use the same lottery because the auction draws one bid-consistent ranking for all advertisers.

\citet{hln} prove that computing an approximate ROI equilibrium in generalized second-price (GSP) auctions is $\PPAD$-complete for every fixed rational tolerance in $(0,1)$. In their reduction, all products are displayed at the same click-through rate (CTR). Even then, one advertiser's bid can set another's price, allowing GSP payments to transmit circuit variables encoded in bid multipliers. Under VCG~\citep{vickrey,clarke,groves}, however, each advertiser pays for the extra clicks its rivals gain when its product \emph{catalog} is removed. With all products displayed at the same CTR, moving up yields no extra clicks. VCG payments are therefore zero and cannot transmit these variables.

An \emph{ROI-constrained autobidding equilibrium} (ABE-R) consists of multipliers and a ranking lottery satisfying the ROI and cap conditions above. Such equilibria exist~\citep{dlpst}. When CTRs differ, moving up can increase an advertiser's value and affect another's payment. We must therefore find their multipliers jointly. This can make computing an ABE-R particularly hard. \emph{How hard is it to compute an ABE-R? Which complexity class contains the approximate problem?}

We prove that computing an exact ABE-R is $\PPAD$-hard. We then relax the spending floor for advertisers below the cap. Even with this relaxation, we show that computing an $\eps$-approximate ABE-R is $\PPAD$-complete for every fixed rational $0<\eps<1$.

\emph{Given these hardness results, when can we compute an ABE-R in polynomial time?} For a fixed number of positive-CTR slots, we give an FPT algorithm that computes an exact ABE-R in polynomial time. The algorithm uses product values to select at most as many catalogs as there are positive-CTR slots. To compute payments, it needs only one bid from outside the selected catalogs.

\subsection{Main Results}

Let $n$, $m$ and $K$ denote the numbers of advertisers, products and positive-CTR slots, respectively, and let $L$ denote the input length. For advertiser $i$, let $P_i$ and $V_i$ denote its expected payment and value. Both exact and approximate ABE-R require $P_i\le V_i$. If the multiplier $\alpha_i$ is below the cap $A$, exact ABE-R requires $P_i=V_i$, whereas $\eps$-approximate ABE-R requires $P_i\ge(1-\eps)V_i$~\citep{hln}. Theorem~\ref{thm:threshold} gives the complexity of computing these two equilibria.

\begin{theorem}\label{thm:threshold}
Computing an exact ABE-R is $\PPAD$-hard. Computing a rational $\eps$-approximate ABE-R is $\PPAD$-complete for every fixed rational $0<\eps<1$.
\end{theorem}

\begin{proof}
Theorem~\ref{thm:membership} gives $\PPAD$ membership for approximate ABE-R with $\eps$ as input. Theorem~\ref{thm:hardness} gives both hardness results.
\end{proof}

While Theorem~\ref{thm:threshold} establishes hardness in general, Theorem~\ref{thm:fpt} gives an FPT algorithm for exact ABE-R parameterized by the number $K$ of positive-CTR slots.

\begin{theorem}\label{thm:fpt}
An FPT algorithm parameterized by $K$ computes an exact ABE-R in multi-product VCG auctions in time $(K+1)^{O(K)}\poly(L)$.
\end{theorem}

\subsection{Related Work}

\para{Pacing and Throttling.} First-price budget pacing admits a convex program~\citep{firstprice}. In second-price auctions, approximate budget pacing is $\PPAD$-complete~\citep{spbudget}, and ROI pacing is hard at constant error~\citep{roiweak}. \citet{thresholdbudget} proves hardness for budget pacing and throttling at every fixed tolerance in $(0,1)$. For a fixed number of goods, \citet{fewgoods} compute exact second-price budget pacing equilibria in polynomial time by partitioning the space of highest bids. Exact equilibrium computation is $\mathsf{FIXP}$-complete for second-price ROI pacing, GSP auctions with budget constraints and second-price throttling~\citep{exactauto,shimizu}. \citet{exactauto} prove the same for ROI-constrained GSP and show that finding a control vector within a given distance of an exact equilibrium is $\mathsf{FIXP}_{a}$-complete in all four models.

\para{Sponsored Shopping and Structural Restrictions.} Prior work studies welfare in position auctions and constrained bidding~\citep{varian,aggarwal,mehta,dlpst}. Fixing the number of buyers, goods or valuation types can make second-price budget pacing tractable~\citep{fewbuyers,fewgoods}. For GSP without self-pricing, \citet{fewgsp} give exact algorithms for fixed $K$. Their ROI algorithm searches over at most $K+2$ nonunit multipliers in time $m^{O(K^2)}$. In VCG, we select catalogs first to keep $K$ out of the exponent of $m$.

\para{Circuit Reductions.} For the generalized circuit problem ($\eps$-GCircuit)~\citep{cdt}, \citet{rubinstein} proved $\PPAD$-hardness for some constant $\eps>0$, and \citet{dfhm} used Pure-Circuit to extend it to every $0<\eps<0.1$. We give a reduction from the bounded-forward-span variant of Pure-Circuit used by \citet{hln}. In VCG auctions, removing a catalog can open slots for several rival products. To control the cost of filling these slots, we reverse the order in which each group of gates receives its inputs and use one auxiliary advertiser to supply bids.

\section{Preliminaries}\label{sec:model}

\subsection{Auction Model}\label{sec:autobidding-model}

\para{Auction Model and Bids.} Let $G$ be a VCG auction with $n\ge1$ advertisers and $m$ products. Write $[r]=\{1,\ldots,r\}$ for any positive integer $r$. Each product $g\in[m]$ has a positive rational value per click $v_g$ and an owner $o(g)\in[n]$. The products owned by advertiser $i$ form its \emph{catalog}. Each catalog is nonempty.

At most $m$ products can be displayed, so we consider the first $m$ slots, padding with zero CTRs if necessary. Let $c_t$ be the rational CTR of slot $t\in[m]$ and $K$ the number of slots with positive CTRs. For $K>0$, we have $1\ge c_1\ge\cdots\ge c_K>0$. We set $c_t=0$ for $K<t\le m$, so all CTRs are zero when $K=0$.

To bid for these slots, advertiser $i$ uses a single \emph{bid multiplier} $\alpha_i$ for its entire catalog. The multiplier vector $\alpha=(\alpha_1,\ldots,\alpha_n)$ gives product $g$ the bid $b_g=\alpha_{o(g)}v_g$. Each multiplier lies in $[1,A]$, where $A$ is the \emph{multiplier cap}. By default, we use the \emph{canonical cap} $A=1+(\sum_{g\in[m]}v_g)/\min_{g\in[m]}v_g$. In the exact algorithm, we also allow any given rational cap $A>1$.

\para{Rankings and Payments.} A \emph{full ranking} $\sigma=(\sigma(1),\ldots,\sigma(m))$ lists each product exactly once. The ranking is \emph{legal} at $\alpha$ if $b_{\sigma(1)}\ge\cdots\ge b_{\sigma(m)}$. The first $K$ products occupy the corresponding display slots. For a legal ranking $\sigma$, advertiser $i$'s value is the sum of its products' values per click weighted by their assigned CTRs. Weighting bids by the same CTRs gives the \emph{reported welfare}, which every legal ranking maximizes. Denote these quantities by
\[
 V_i(\sigma)=\sum_{t:o(\sigma(t))=i}c_t v_{\sigma(t)},\quad
 W(\alpha)=\sum_{t=1}^{m}c_t b_{\sigma(t)} .
\]

Advertiser $i$ contributes $\alpha_i V_i(\sigma)$ to $W(\alpha)$, so its rivals contribute $W(\alpha)-\alpha_i V_i(\sigma)$. Let $H_i(\alpha)$ be the maximum reported welfare of these rivals after removing advertiser $i$'s catalog, with empty slots contributing zero. Advertiser $i$'s \emph{VCG payment} is
\[
 P_i(\sigma,\alpha)=H_i(\alpha)-W(\alpha)+\alpha_i V_i(\sigma).
\]
Thus advertiser $i$ pays the increase in its rivals' reported welfare when its catalog is removed.

\para{Randomized Allocations.} When bids tie, different legal rankings can give an advertiser different values and payments. To resolve ties, the auction can randomize over rankings. A \emph{randomized allocation} is a probability distribution $\pi$ over full rankings. The auction draws ranking $\sigma$ with probability $\pi_\sigma$ and displays its first $K$ products. The same draw determines the allocation for all advertisers. The allocation is \emph{bid-consistent} at $\alpha$ if every ranking with positive probability is legal at $\alpha$. Under such an allocation, advertiser $i$'s expected value is $V_i(\pi)=\sum_\sigma\pi_\sigma V_i(\sigma)$ and its expected payment is $P_i(\pi,\alpha)=\sum_\sigma\pi_\sigma P_i(\sigma,\alpha)$. Both sums run over the support of $\pi$.

Since $W$ and $H_i$ depend only on bids, ties affect $P_i$ only through $V_i$. Taking expectations and omitting arguments gives
\begin{equation}\label{eq:vcg}
\left\{
\begin{aligned}
 P_i&=H_i-W+\alpha_i V_i,\\
 V_i-P_i&=W-H_i-(\alpha_i-1)V_i .
\end{aligned}
\right.
\end{equation}
Rivals can keep their slots after removal, so $P_i\ge0$. The auction before removal can also use any allocation available after removal, so $H_i\le W$ and hence $P_i\le\alpha_i V_i$.

\subsection{Autobidding Equilibria}

\citet[Theorem~1]{dlpst} show that some multipliers and a bid-consistent lottery satisfy all ROI constraints in expectation, with slack only at the cap. We define this exact ABE-R and adapt the approximation of \citet{hln} to VCG.

\begin{definition}[ROI-constrained VCG equilibrium, \citealp{dlpst}]\label{def:abe-r}
In a VCG auction $G$ with ROI target one and multiplier cap $A$, let $\alpha=(\alpha_i)_{i\in[n]}$ be a multiplier vector and $\pi$ a probability distribution over full rankings legal at $\alpha$. We call $(\alpha,\pi)$ an \emph{exact ABE-R} if
\begin{equation}\label{eq:exact-abe-r}
\left\{
\begin{aligned}
 &1\le\alpha_i\le A,\\
 &P_i\le V_i,\\
 &P_i<V_i\ \Longrightarrow\ \alpha_i=A
\end{aligned}
\right.
\qquad (i=1,\ldots,n).
\end{equation}
For $\eps\in[0,1]$, an \emph{$\eps$-approximate ABE-R} replaces only the last condition in \eqref{eq:exact-abe-r} by $P_i<(1-\eps)V_i\Longrightarrow\alpha_i=A$. Thus $\eps=0$ gives exact ABE-R and $\eps=1$ removes the spending floor.
\end{definition}

An algorithm for exact ABE-R is \emph{fixed-parameter tractable} (FPT) in $K$ if it runs in $f(K)\poly(L)$ time for some computable $f$, with the polynomial degree independent of $K$.

\subsection{Pure-Circuit}

To prove $\PPAD$-hardness, we reduce from \emph{Pure-Circuit}. We use the spending requirements in Definition~\ref{def:abe-r} to enforce gate constraints through VCG payments. A Pure-Circuit instance consists of a node set $V$ and a collection of gates. Each node is the output of exactly one gate. An assignment $x:V\to\{0,1,\botv\}$ gives each node $u$ a value $x_u$. The values $0$ and $1$ are \emph{pure}, and $\botv$ is \emph{impure}. The assignment must satisfy every gate, including gates on cycles.

The original problem uses NOR and a \emph{purification} gate (PURIFY)~\citep{dfhm}. PURIFY copies a pure input to both outputs and gives at least one pure output on an impure input. Negating both outputs turns PURIFY into \emph{negative purification} (NPURIFY), and negating them again recovers PURIFY. Following \citet{hln}, we use NOT, NOR and NPURIFY. A NOT gate with input $u$ and output $v$ requires $x_v=1-x_u$ if $x_u$ is pure. A NOR gate with inputs $u,v$ and output $w$ requires $x_w=0$ if either input is $1$, and $x_w=1$ if both inputs are $0$. In all other cases, NOT and NOR leave their outputs unrestricted. An NPURIFY gate has input $u$ and outputs $v,w$, with $u,v,w$ distinct. If $x_u$ is pure, it requires $x_v=x_w=1-x_u$. If $x_u=\botv$, at least one of $x_v$ and $x_w$ must be pure.

\para{Bounded Forward Span.} In addition to these gate constraints, we use a gate order to bound how far a wire from an earlier gate can reach. Let $g_j$ denote the gate at position $j$. A wire from gate $g_I$ to gate $g_J$ is \emph{forward} if $I<J$ and \emph{backward} if $I>J$. A forward wire has \emph{span} $J-I$. Theorem~6.2 of \citet{hln} proves $\PPAD$-hardness for NOT, NOR and NPURIFY when every forward wire has span at most five and backward wires are unrestricted. We use this span bound to limit how many groups of gates a forward wire can cross and thus how much an advertiser pays for supplying an input (Section~\ref{sec:hardness}).

\section{Technical Overview}\label{sec:overview}

\subsection{PPAD Complexity}

\para{Membership.} We reduce $\eps$-approximate ABE-R to finding a fixed point of a piecewise-linear circuit (Linear-FIXP)~\citep{ey}. The circuit must represent a common lottery at ties without multiplying unknown bids by unknown probabilities. Using the linear-OPT framework of \citet{frhh}, we construct an \emph{assignment matrix} that distributes bid amounts across slots. From this matrix we obtain the scaled value $\alpha_iV_i$ and, by \eqref{eq:vcg}, the payment $P_i$ (Section~\ref{sec:assignment}).

To compare value and payment on the same scale, we still need $\alpha_iP_i$. Underestimating this product could hide overspending, so we approximate it from above with bounded relative error (Section~\ref{sec:scaled}). Following \citet{hln}, we update $\alpha_i$ by comparing $\alpha_iV_i$ with this estimate (Section~\ref{sec:fixed-point}). At a fixed point, the upper estimate prevents overspending and the error bound limits underspending. We then recover the equilibrium lottery from the matrix (Section~\ref{sec:membership-proof}).

\para{Hardness.} To transmit the inputs of Pure-Circuit gates~\citep{dfhm} in VCG, we introduce \emph{layers} that create CTR differences (Section~\ref{sec:vcg-construction}). We call the first $p$ slots a \emph{prefix}. Each layer raises the CTRs of its prefix by $\Delta$. If removing the output advertiser brings an input bid $b$ into this prefix, the output advertiser pays $\Delta b$. This \emph{prefix payment} transmits the input to the output. For NOT, ROI forces the output multiplier down for a high input, and the spending floor forces it up for a low input (Section~\ref{sec:gate-encoding}).

The input advertiser also represents another gate's output. Paying for signal products could erase the shortfall that forces its multiplier up. How can we keep this cost low? Adapting \citet{thresholdbudget}, we copy the input bid $b$ and split an equal number of output products evenly among $k$ bid levels. The \emph{forward payment} is what the output advertiser would pay for all copies. When copies win, the output products that replace them determine the input advertiser's \emph{reverse payment}. Their bids are at most $b$ and halve at each lower level. The geometric sum limits the reverse payment to $2/k$ of the forward payment. For large $k$, the reverse payment is orders of magnitude smaller, too small to erase the shortfall on its own.

Removing the input advertiser, however, can leave vacancies in many layers. Each vacancy from an earlier layer can add a replacement bid to the current prefix, so the geometric sum alone cannot bound the payment. Using the bounded forward span of \citet{hln}, we order layers so that current copies far outnumber these vacancies. More copies let us lower $\Delta$ to reduce the cost per vacancy without weakening the signal (Proposition~\ref{prop:row}).

\subsection{FPT Algorithm}

In the reduction, we use more slots as the circuit grows. For fixed $K$, \citet{fewgsp} enumerate advertiser sets in GSP, putting $K$ in the exponent of the input size. To remove $K$ from this exponent, we introduce \emph{catalog compression} (Section~\ref{sec:compression}). For $n>K>0$, we select the $K$ catalogs with the largest maximum product values. All other advertisers bid truthfully. Since multipliers are at least one, each selected catalog has a bid at least as high as the highest outside bid. Favoring selected products at ties thus fills all $K$ slots. Selecting the catalogs directly keeps $K$ out of the exponent of the input size.

\section{PPAD Membership}\label{sec:membership}

In this section we prove the membership part of Theorem~\ref{thm:threshold}. We allow $\eps$ as input in Theorem~\ref{thm:membership}, so the reduction must run in time polynomial in the combined size of the auction and $\eps$.

\begin{theorem}[$\PPAD$ membership for approximate ABE-R]\label{thm:membership}
Given a multi-product VCG auction $G$ and a rational tolerance $0<\eps<1$, finding an $\eps$-approximate ABE-R with rational multipliers and a common rational lottery over legal rankings is in $\PPAD$.
\end{theorem}

Following \citet{hln}, we adjust each multiplier by comparing the advertiser's expected value and payment. To implement this comparison in Linear-FIXP~\citep{ey,frhh}, we compute $\alpha_i V_i$ and $P_i$ under a common lottery, then estimate $\alpha_i P_i$ from above. The resulting update enforces both spending bounds at a fixed point. Appendix~\ref{app:estimate} proves the three lemmas below.

\subsection{Assignment Matrix for Ties}\label{sec:assignment}

When bids tie, all advertisers must evaluate their outcomes under the same lottery. If product $g$ occupies slot $t$ with probability $a_{gt}$, its contribution to expected reported welfare is $c_t b_g a_{gt}$. The circuit cannot directly multiply the unknown bid $b_g$ by the unknown probability $a_{gt}$. We therefore use the bid amount $x_{gt}=b_g a_{gt}$ as the variable and recover the probabilities only after finding a fixed point.

To assign these amounts, we first sort the bids with minimum and maximum gates. From the sorted bids we obtain the bid $p_t$ at each rank $t$ and the maximum reported welfare $W$. We repeat the sort without catalog $i$ to obtain $H_i$. A legal ranking assigns slot $t$ to a product bidding $p_t$. To enforce this match, we choose an assignment matrix $X=(x_{gt})$ that distributes each bid $b_g$ across slots, fills each slot $t$ to $p_t$ and minimizes the cost of mismatches.
\begin{equation}\label{eq:transport}
\begin{aligned}
 \min_{X\ge0}\ &\sum_{g,t}|b_g-p_t|x_{gt}\\
 \text{subject to }&\sum_t x_{gt}=b_g,\quad\sum_g x_{gt}=p_t .
\end{aligned}
\end{equation}
Any legal ranking gives a zero-cost solution to \eqref{eq:transport}. Thus every positive entry of an optimal $X$ satisfies $b_g=p_t$. Dividing row $g$ by $b_g$ makes each row sum to one. Each column $t$ also sums to one, since all its positive entries share the divisor $p_t$. By Birkhoff's theorem~\citep{birkhoff}, this matrix is a mixture of permutations. Each uses only positive entries, so each ranks products by bid.

We can now compute scaled values and payments directly from the bid amounts. We weight these amounts by CTR and sum over catalog $i$ to obtain $z_i=\alpha_i V_i$. By \eqref{eq:vcg}, we then obtain $P_i$.
\begin{equation}\label{eq:optpay}
 z_i=\sum_{g:o(g)=i}\sum_t c_t x_{gt},\qquad P_i=H_i-W+z_i .
\end{equation}
We solve \eqref{eq:transport} with a linear-OPT gate~\citep{frhh}. Lemma~\ref{lem:assignment} connects its output at a fixed point of the full circuit to the ranking lottery (Appendix~\ref{app:assignment}).

\begin{lemma}[Common lottery]\label{lem:assignment}
At any fixed point, the gate returns an optimal $X$ that induces a common lottery over legal rankings satisfying \eqref{eq:optpay}. From a rational fixed point, we can recover a rational lottery in polynomial time.
\end{lemma}

\subsection{Estimating Scaled Payments}\label{sec:scaled}

At a fixed point, \eqref{eq:optpay} gives $z_i$ and $P_i$ exactly. Since $\alpha_i>0$, comparing $V_i$ with $P_i$ is equivalent to comparing $z_i$ with $\alpha_i P_i$. The latter comparison requires one more product of circuit variables. We approximate only this product.

An underestimate of $\alpha_i P_i$ could hide overspending, so we use an upper estimate. If the estimate is too large, however, it could make spending appear sufficient even when $P_i<(1-\eps)V_i$. Since payments can be arbitrarily small, a fixed additive error cannot protect this spending floor. We therefore bound the error relative to the scaled payment.

By \eqref{eq:vcg}, $0\le P_i\le z_i\le U$, where $U=A\sum_g v_g$ bounds the total reported welfare. In Lemma~\ref{lem:product} we construct an upper estimate that meets the relative error bound even at zero.

\begin{lemma}[One-sided payment estimate]\label{lem:product}
For $1\le\alpha_i\le A$ and $0\le P_i\le U$, a rational piecewise-linear circuit of size $O(1+\log(A/\eps))$ computes an estimate $\widetilde T_i$ such that
\[
 \alpha_i P_i\le\widetilde T_i\le(1+\eps/4)\alpha_i P_i.
\]
\end{lemma}

We normalize the two factors by setting $x=\alpha_i/A$ and $y=P_i/U$. In $2xy=((x+y)^2-x^2)-(y^2-0^2)$, each pair of arguments differs by $y$. On a grid of spacing $h$, the error in linearly interpolating $u^2$ is $h$-Lipschitz. Thus replacing each square by its interpolant changes $xy$ by at most $hy$. We add $hy$ to obtain an upper estimate with excess at most $2hy\le(\eps/4)xy$ for $h\le\eps/(8A)$, since $x\ge1/A$. Appendix~\ref{app:product} constructs the circuit.

\subsection{The Multiplier Update}\label{sec:fixed-point}

We adjust $\alpha_i$ by the difference between the scaled value $z_i=\alpha_i V_i$ and the estimated scaled payment $\widetilde T_i$. Writing $\clip_{[1,A]}$ for projection onto $[1,A]$, we update
\begin{equation}\label{eq:multiplier-update}
 \alpha_i\gets\clip_{[1,A]}(\alpha_i+z_i-\widetilde T_i).
\end{equation}

At a fixed point, if $\alpha_i<A$, then $z_i\le\widetilde T_i$, since otherwise the update would increase $\alpha_i$. Similarly, if $\alpha_i>1$, then $z_i\ge\widetilde T_i$. Lemma~\ref{lem:update} translates these inequalities into spending bounds (Appendix~\ref{app:lottery}).

\begin{lemma}[Spending at a fixed point]\label{lem:update}
Suppose $0\le P_i\le\alpha_iV_i$ and $\widetilde T_i$ satisfies the bounds in Lemma~\ref{lem:product}. At any fixed point of \eqref{eq:multiplier-update},
\[
 P_i\le V_i,\qquad \alpha_i<A\implies P_i\ge(1-\eps)V_i.
\]
\end{lemma}

\subsection{Completing the Proof}\label{sec:membership-proof}

Lemma~\ref{lem:update} gives the spending bounds at a fixed point of the multiplier update. To prove Theorem~\ref{thm:membership}, we now combine the three constructions into a single circuit and show how to recover an equilibrium from any rational fixed point.

\begin{proof}[Proof of Theorem~\ref{thm:membership}]
We use the linear-OPT gate for \eqref{eq:transport} and compute $z_i$ and $P_i$ by \eqref{eq:optpay}. The gate guarantees optimality only at a fixed point. To keep the estimate defined throughout the circuit domain, we apply Lemma~\ref{lem:product} to $\alpha_i$ and $\clip_{[0,U]}(P_i)$. We use this estimate in \eqref{eq:multiplier-update}.

The resulting circuit is rational and piecewise linear. Its sorting networks and linear-OPT gate have polynomial size. By Lemma~\ref{lem:product}, the $n$ payment estimates also have polynomial size since $\log A$ and $\log(1/\eps)$ are polynomial in $L$. By rescaling the domain to a unit box, we obtain a Linear-FIXP instance in $\PPAD$~\citep{ey,frhh}.

At a fixed point, Lemma~\ref{lem:assignment} gives a common lottery with $0\le P_i\le z_i\le U$. Projection onto $[0,U]$ therefore leaves each payment unchanged. Lemma~\ref{lem:product} applies to the actual payments, and Lemma~\ref{lem:update} gives both spending bounds. Given a polynomial-size rational fixed point, we recover the common lottery in polynomial time by Lemma~\ref{lem:assignment}. Together with the multipliers, this lottery forms an $\eps$-approximate ABE-R by Definition~\ref{def:abe-r}.
\end{proof}

\section{PPAD-Hardness}\label{sec:hardness}

In this section we prove the hardness part of Theorem~\ref{thm:threshold}. We state both cases together in Theorem~\ref{thm:hardness}.

\begin{theorem}[$\PPAD$-hardness of exact and approximate ABE-R]\label{thm:hardness}
For every fixed rational $0<\eps<1$, computing a rational $\eps$-approximate ABE-R in multi-product VCG auctions is $\PPAD$-hard. Computing an exact ABE-R is also $\PPAD$-hard.
\end{theorem}

We reduce bounded-forward-span Pure-Circuit~\citep{hln} to one VCG auction. Let $\rho=1-\eps$, so $\rho=1$ in the exact case. Below the cap, $\rho V_i\le P_i\le V_i$. Throughout this section we use unnormalized CTRs, since normalization scales payments and values by the same factor and preserves both bounds. In Sections~\ref{sec:gate-encoding}--\ref{sec:combine-gates} we use these bounds to encode gates, price their inputs and combine them. In Section~\ref{sec:hardness-proof} we decode any equilibrium into a circuit solution.

\subsection{Gate Encoding and Decoding}\label{sec:gate-encoding}

We assign each variable $x_i$ a distinct advertiser $i$. How can its continuous multiplier $\alpha_i$ encode three values? We use a fixed \emph{catalog factor} $t_i>0$ to scale $\alpha_i$ into a \emph{signal} $\beta_i=t_i\alpha_i$. Low signals encode $0$, the signal $1$ encodes $1$, and intermediate signals encode $\botv$. Scaling lets us vary each catalog's base value without changing the encoding (Appendix~\ref{app:products}).

To decode the signals, we set $\mu=\rho/4$ and $\beta_{\mathrm{low}}=\mu^2/8$. We then apply the \emph{decoding rule}
\[
x_i=\begin{cases}
0 & \text{if }0<\beta_i\le\beta_{\mathrm{low}},\\
\botv & \text{if }\beta_{\mathrm{low}}<\beta_i<1,\\
1 & \text{if }\beta_i=1.
\end{cases}
\]
In Section~\ref{sec:combine-gates} we prove that all signals lie in $(0,1]$ at equilibrium.

For NOT, a high signal forces $0$. For NOR, either signal alone can force $0$, so we add the signals. Let $S_{\mathrm{in}}$ be $\beta_{\mathrm{in}}$ for NOT and NPURIFY and $\beta_{\mathrm{in},1}+\beta_{\mathrm{in},2}$ for NOR. For each output we choose a threshold $\gamma_{\mathrm{out}}$ and impose the \emph{encoding rule}
\begin{equation}\label{eq:force}
\left\{
\begin{aligned}
 S_{\mathrm{in}}\le\mu\gamma_{\mathrm{out}}&\ \Longrightarrow\ x_{\mathrm{out}}=1,\\
 S_{\mathrm{in}}\ge\gamma_{\mathrm{out}}&\ \Longrightarrow\ x_{\mathrm{out}}=0.
\end{aligned}
\right.
\end{equation}
\begin{table}[htbp]
\centering
\caption{Gate outputs for $S=S_{\mathrm{in}}$. Both NPURIFY outputs are $1$ when $S\le\mu^2$ and $0$ when $S\ge 1$.}
\label{tab:vcg-gates}
\small
\renewcommand{\arraystretch}{1.05}
\setlength{\tabcolsep}{1.5pt}
\thickmuskip=2mu
\begin{tabular*}{\columnwidth}{@{\extracolsep{\fill}}lccc@{}}
\toprule
Gate & $S$ & \multicolumn{2}{c@{}}{Forced outputs} \\
\midrule
NOT & $\beta_{\mathrm{in}}$ & $S\le\mu^2\Rightarrow x_{\mathrm{out}}=1$ & $S\ge\mu\Rightarrow x_{\mathrm{out}}=0$ \\
\midrule
NOR & $\beta_{\mathrm{in},1}+\beta_{\mathrm{in},2}$ & $S\le\mu^2\Rightarrow x_{\mathrm{out}}=1$ & $S\ge\mu\Rightarrow x_{\mathrm{out}}=0$ \\
\midrule
NPURIFY & $\beta_{\mathrm{in}}$ & $S\le\mu\Rightarrow x_{\mathrm{out},2}=1$ & $S\ge\mu\Rightarrow x_{\mathrm{out},1}=0$ \\
\bottomrule
\end{tabular*}
\end{table}

Table~\ref{tab:vcg-gates} gives the resulting conditions for each output. For NOT and NOR we set $\gamma_{\mathrm{out}}=\mu$. Even two inputs encoding $0$ sum to at most $2\beta_{\mathrm{low}}<\mu^2$, whereas one input encoding $1$ suffices to reach $\mu$. NPURIFY must also give a pure output on an impure input. With thresholds $\mu$ and $1$, the first output is $0$ for $\beta_{\mathrm{in}}\ge\mu$ and the second is $1$ for $\beta_{\mathrm{in}}\le\mu$. Lemma~\ref{lem:decode} verifies all three gates (Appendix~\ref{app:gate-encoding}).

\begin{lemma}[Gate encoding]\label{lem:decode}
If all signals lie in $(0,1]$ and every output satisfies \eqref{eq:force}, the decoded assignment satisfies all gates.
\end{lemma}

\para{From Thresholds to Payments.} How can the spending bounds enforce~\eqref{eq:force}? We make the target payment grow with the input sum while keeping the output advertiser's value nearly fixed. For a payment scale $T_{\mathrm{out}}>0$, we set the target payment to $S_{\mathrm{in}}T_{\mathrm{out}}$ and the base value to $B_{\mathrm{out}}=\gamma_{\mathrm{out}}T_{\mathrm{out}}/2$.

At the lower threshold the target is $\rho B_{\mathrm{out}}/2$, only half the spending floor on the base value. At the upper threshold it is $2B_{\mathrm{out}}$, twice the base value. These gaps allow small errors. In the first case we need only show that $\beta_{\mathrm{out}}<1$ would violate the spending floor, and in the second that $\beta_{\mathrm{out}}>\beta_{\mathrm{low}}$ would violate ROI.

\subsection{Prefix Payments}\label{sec:vcg-construction}

With full display, GSP can transmit signals at a common CTR. In VCG, removing a catalog then gives rivals no extra clicks, so payments vanish. We create CTR differences using \emph{layers}. Each layer specifies a group of products and raises the CTR of a prefix of the common ranking.

We group the layers designed to charge one advertiser, the \emph{receiver}, into a \emph{row}. Each \emph{read layer} charges the receiver based on the bids of one rival, the \emph{sender}, and thus transmits the sender's signal. We add one \emph{upper test layer} to each row to keep the receiver's signal at most $1$. Since NOR adds two input signals (Table~\ref{tab:vcg-gates}), its row has two read layers and one upper test layer.

We vary the bid scale $s_{\mathrm{layer}}>0$ across read layers to send the same signal at different ranks. With sender catalog factor $t_{\mathrm{cat}}$, a signal product $g$ has value per click $v_g=t_{\mathrm{cat}}s_{\mathrm{layer}}$ and bid
\[
 b_g=\alpha_{\mathrm{in}}v_g
 =\underbrace{t_{\mathrm{cat}}\alpha_{\mathrm{in}}}_{\beta_{\mathrm{in}}}\,s_{\mathrm{layer}} .
\]

\para{Pricing a Signal.} If an advertiser holds $z$ slots in the prefix of a legal ranking, its \emph{replacement bids} are the $z$ highest rival bids outside it, padded with zeros. Lemma~\ref{lem:prefix} gives the charge (Appendix~\ref{app:prefix}).

\begin{lemma}[Prefix payments]\label{lem:prefix}
Increasing all CTRs in a prefix by $\Delta$ increases each advertiser's payment by $\Delta$ times the sum of its replacement bids.
\end{lemma}

The full prefix adds value but no payment. In a read layer, suppose removing the receiver brings $n_{\mathrm{sig}}$ signal copies into the prefix. We choose the increment so they contribute
\[
 \underbrace{n_{\mathrm{sig}}}_{\text{copies}}\cdot
 \underbrace{\beta_{\mathrm{in}}s_{\mathrm{layer}}}_{\text{bid per copy}}\cdot
 \underbrace{\frac{T_{\mathrm{out}}}{n_{\mathrm{sig}}s_{\mathrm{layer}}}}_{\text{CTR increment}}
 =\beta_{\mathrm{in}} T_{\mathrm{out}} .
\]
Both NOR inputs use the same $T_{\mathrm{out}}$, so their charges sum to $S_{\mathrm{in}}T_{\mathrm{out}}$. Doubling the copies and halving the CTR increment in either layer preserves this sum.

\subsection{Combining the Gates}\label{sec:combine-gates}

The sender also represents a gate output. To force this output to $1$, the gate relies on a spending shortfall whenever the sender's signal is below $1$. If its signal products win slots, the extra payments could erase that shortfall. How can we charge the receiver for the signal while charging the sender very little?

We repeat the sender's bid and space the receiver's bids geometrically. To keep the sender's copies available after removing the receiver, we separate sender and receiver with two private NOT gates per input, even on self-loops (Appendix~\ref{app:rows}).

We give the receiver one product per signal copy and divide these products evenly among $k$ bid levels, each twice the preceding one. If $\beta_{\mathrm{out}}>\beta_{\mathrm{low}}$, all receiver products outbid the copies, so removing the receiver brings every copy into the prefix. If a copy wins at bid $b$, the highest losing receiver bid is at most $b$. Each lower level halves this bound. With $n_{\mathrm{sig}}/k$ products per level, their sum is at most $(n_{\mathrm{sig}}/k)(b+b/2+\cdots)=2n_{\mathrm{sig}}b/k$. These bids thus cost the sender at most $2/k$ of the charge for all copies. Lemma~\ref{lem:read} bounds the sender's and receiver's payments $P_{\mathrm{send}}$ and $P_{\mathrm{recv}}$ from this layer, allowing error $\tau$ for other replacements (Appendix~\ref{app:products}).

\begin{lemma}[Signal transmission]\label{lem:read}
At every $\eps$-approximate ABE-R of the constructed auction, each read layer satisfies
\[
\left\{
\begin{aligned}
 P_{\mathrm{send}}&\le\tau T_{\mathrm{out}},\\
 P_{\mathrm{recv}}&\le(\beta_{\mathrm{in}}+\tau)T_{\mathrm{out}}.
\end{aligned}
\right.
\]
If $\beta_{\mathrm{out}}>\beta_{\mathrm{low}}$, then $P_{\mathrm{recv}}\ge\beta_{\mathrm{in}}T_{\mathrm{out}}$.
\end{lemma}

Removing the sender also leaves vacancies in earlier layers. Each can add a replacement bid. How can we reduce this cost without weakening the signal? We multiply the copy count and divide the CTR increment by the same factor to keep the signal charge fixed (Section~\ref{sec:vcg-construction}). To keep copy counts polynomial, we group rows into batches. Within each batch we increase counts geometrically and process reads in reverse row order. By bounded forward span, copies carried over to a costly read in the next batch were sent near the start of the preceding batch, when counts were small (Lemma~\ref{lem:history}).

\para{Enforcing the Order.} The layer order depends on unknown multipliers. To bound them, we use an auxiliary advertiser, the \emph{guard}, whose spending floor forces it to the cap. If the largest signal exceeded one, its advertiser would overspend against the guard. Since we choose $t_iA>1$, the bound $\beta_i\le1$ keeps each row below the cap, so its spending floor applies. The guard's backup bids now exclude later products from the prefix. Given the vacancy bound, a signal too small to preserve the layer order would violate the spending floor (Lemmas~\ref{lem:cap}--\ref{lem:floor}).

With this order, the receiver's charges add across inputs. If $\beta_{\mathrm{out}}<1$, the total payment is at most $(S_{\mathrm{in}}+2\tau)T_{\mathrm{out}}$. If $\beta_{\mathrm{out}}>\beta_{\mathrm{low}}$, it is at least $S_{\mathrm{in}}T_{\mathrm{out}}$. These bounds give the two contradictions in Section~\ref{sec:gate-encoding}. Appendix~\ref{app:rows-proof} proves Lemma~\ref{lem:read} and Proposition~\ref{prop:row}.

\begin{proposition}[Gate implementation]\label{prop:row}
Every $\eps$-approximate ABE-R of the constructed auction satisfies $0<\beta_i\le1$ for every row $i$ and enforces \eqref{eq:force} at every output.
\end{proposition}

\subsection{Completing the Proof}\label{sec:hardness-proof}

By Proposition~\ref{prop:row}, every output satisfies~\eqref{eq:force} simultaneously. We can therefore decode all signals at once, even on cycles. By Lemma~\ref{lem:decode} the decoded values satisfy every gate. Each pair of private NOT gates transmits a pure input unchanged. What if the original input is impure? A NOR gate still receives any pure $1$ on its other input, and NPURIFY gives at least one pure output for every input. Thus discarding the private variables preserves all original gate constraints (Appendix~\ref{app:rows}).

Copy counts restart in each batch of constant size, so their maximum depends only on $\rho$. Lemma~\ref{lem:auction-size} bounds the reduction cost (Appendix~\ref{app:size}).

\begin{lemma}[Construction and decoding]\label{lem:auction-size}
For fixed rational $\rho\in(0,1]$, construction takes polynomial time in the circuit size, and decoding takes polynomial time in the combined size of the circuit and the equilibrium.
\end{lemma}

We now prove Theorem~\ref{thm:hardness}.
\begin{proof}[Proof of Theorem~\ref{thm:hardness}]
We set $\rho=1-\eps$ for approximation and $\rho=1$ for exact computation. In both cases we construct the auction in polynomial time (Lemma~\ref{lem:auction-size}) and decode any returned equilibrium into a solution of bounded-forward-span Pure-Circuit. Both hardness results follow from Theorem~6.2 of \citet{hln}.
\end{proof}

\section{The FPT Algorithm}\label{sec:algorithm}

In this section we prove Theorem~\ref{thm:fpt}. At most $K$ advertisers receive clicks in each ranking. However, guessing their identities can take $\binom{n}{K}$ trials, and losing bids still affect payments.

\subsection{Algorithm}\label{sec:algorithm-steps}

In Algorithm~\ref{alg:search} we select catalogs by value, search over their bid orders and extend the resulting lottery to all products. Appendix~\ref{app:recovery} gives the proofs and running time analysis.

\begin{algorithm}[!htbp]
\caption{Exact ABE-R with few display slots}\label{alg:search}
\small
\raggedright
\setlength{\parskip}{0pt}
\setcounter{algline}{0}
\renewcommand{\algphase}[1]{%
  \par\vspace{.5\baselineskip}\noindent\textbf{#1}\par\vspace{.5\baselineskip}}
\noindent\makebox[4em][l]{\textbf{Input:}}A multi-product VCG auction $G$ with cap $A$.\par
\noindent\makebox[4em][l]{\textbf{Output:}}An exact ABE-R $(\alpha,\pi)$ for $G$.\par
\algphase{\hyperref[sec:compression]{\textcolor{black}{Phase I. Catalog Compression}}}
\algstep{\textbf{if} $K=0$ \textbf{then return} $(1,\ldots,1)$ and a ranking by value.}
\algstep{Take the top $r=\min\{n,K\}$ catalogs by maximum value.}
\algstep{Keep each selected catalog's top $K$ products (all if fewer).}
\algstep{Keep $A$ and set outside multipliers to one.}
\algstep{Let $q$ be the highest outside bid, or $0$ if none.}
\algphase{\hyperref[sec:tie-lottery]{\textcolor{black}{Phase II. Search over Bid Orders}}}
\algstep{\textbf{for each} nonempty bid face $F\subseteq[1,A]^r$ \textbf{do}}
\algstep[1]{Compute $W$ and each $H_i$ on $F$, using $q$ only in $H_i$.}
\algstep[1]{Build the simplex cover of Lemma~\ref{lem:cover}.}
\algstep[1]{\textbf{for each} simplex in the cover \textbf{do}}
\algstep[2]{Test \eqref{eq:system} for a feasible pair $(\alpha,w)$.}
\algstep[2]{\textbf{if} feasible \textbf{then} \textbf{exit both loops} with $(\alpha,w)$.}
\algstep[1]{\textbf{end for}}
\algstep{\textbf{end for}}
\algphase{\hyperref[sec:equilibrium-recovery]{\textcolor{black}{Phase III. Equilibrium Recovery}}}
\algstep{Expand $w$ into a lottery over priority rankings.}
\algstep{Extend each ranking by Lemma~\ref{lem:compress} to obtain $\pi$.}
\algstep{\textbf{return} the full multiplier vector and $\pi$.}
\end{algorithm}

\para{\phantomsection\label{sec:compression}Phase I. Catalog Compression.} Since each multiplier is at least one, a catalog's highest value bounds its highest bid from below. For $K>0$, we select the $r=\min\{n,K\}$ catalogs with the largest such bounds. We keep the top $K$ products in each, or all if fewer, breaking ties by index. The common multiplier preserves their order, so each omitted product still ranks behind $K$ others even if a rival catalog is removed.

We set the multipliers of unselected advertisers (\emph{outsiders}) to one. If there are outsiders, each selected catalog has a bid at least as high as the highest outside bid $q$. We favor selected products at ties, so outsiders get no slots. Removing one selected catalog leaves $K-1$ such bids. In the \emph{reduced market}, we thus need $q$ only for the last slot when computing $H_i$. Lemma~\ref{lem:compress} shows why one copy suffices.

\begin{lemma}[Restoring the catalogs]\label{lem:compress}
If all outsiders bid truthfully, every legal ranking of the reduced market extends to a legal ranking of the full market preserving the displayed products, their slots and the selected advertisers' payments.
\end{lemma}

It therefore suffices to find a reduced equilibrium. Lemma~\ref{lem:exist} guarantees one even though $q$ affects only payments. The proofs of Lemmas~\ref{lem:compress} and~\ref{lem:exist} are in Appendices~\ref{app:compression} and~\ref{app:exist}.

\begin{lemma}[Existence in the reduced market]\label{lem:exist}
The reduced market admits an exact ABE-R.
\end{lemma}

\para{\phantomsection\label{sec:tie-lottery}Phase II. Search over Bid Orders.} We partition $[1,A]^r$ by pairwise comparisons of selected bids and $q$ and by the box boundaries. Each relatively open \emph{bid face} $F$ fixes the bid order and capped advertisers. We include lower-dimensional faces to allow ties.

The bid order determines the legal rankings, and each ranking fixes every advertiser's value. For fixed bids, payments depend on the lottery only through the expected value vector $V$ by \eqref{eq:vcg}. Which vectors can a common lottery realize? If two products tie for the only remaining slot, their winning probabilities must sum to one. Mixing complete rankings enforces such constraints at every tie.

To construct a \emph{priority ranking}, we break all ties by one advertiser order, then by product index. We call its value vector a \emph{priority vector}. At a tied bid $b$, a slot of CTR $c$ adds $bc$ to the winner's reported value. Ordering advertisers by decreasing weight therefore maximizes a weighted sum of reported values at every tie. To maximize $\sum_i \lambda_i V_i$, we use weights $\lambda_i/\alpha_i$ on the reported values $\alpha_i V_i$. This single priority order works for all ties. Lemma~\ref{lem:cover} characterizes the resulting value polytope.

\begin{lemma}[Value polytope]\label{lem:cover}
For any bid face $F$, the attainable expected value vectors form the convex hull of the priority vectors. This hull can be covered by at most $r!(r-1)!$ simplices, each with at most $r$ vertices.
\end{lemma}

Why use simplices? By testing one simplex at a time, we reduce the number of weights from $r!$ to at most $r$. This lowers the exponent in the time bound for each test. In Appendix~\ref{app:flags} we construct this cover and express each simplex vertex as a convex combination of priority vectors in $(r+1)^{O(r)}\poly(L)$ time. For a simplex with vertices $v^j$, we write $V=\sum_j w_jv^j$ with convex weights $w_j$. A pair $(\alpha,w)$ is \emph{feasible} if $\alpha\in F$ and $V_i-P_i\ge0$ for each selected advertiser, with equality below the cap. Since $F$ fixes the order even after catalog removal, $W$ and $H_i$ are affine in $\alpha$. By \eqref{eq:vcg}, the only nonlinear term in $V_i-P_i$ is the product $\alpha_i V_i$. Since $V_i$ is linear in the weights, the constraints are quadratic in at most $2r$ variables. Lemma~\ref{lem:face-search} bounds the search time (Appendix~\ref{app:face-search}).

\begin{lemma}[Equilibrium search]\label{lem:face-search}
For $K>0$, Phase~II finds a feasible pair $(\alpha,w)$ in $(K+1)^{O(K)}\poly(L)$ time.
\end{lemma}

\para{\phantomsection\label{sec:equilibrium-recovery}Phase III. Equilibrium Recovery.} A single ranking need not realize a simplex vertex. We therefore mix the vertex lotteries from Appendix~\ref{app:flags} with the weights $w_j$ from Phase~II. This gives $V$ and, since the multipliers are fixed, exactly the payments in the test by \eqref{eq:vcg}. We extend each ranking by Lemma~\ref{lem:compress} to obtain $\pi$. Appendix~\ref{app:exact-search} gives the details and running time.

\subsection{Completing the Proof}\label{sec:fpt-proof}

We now prove Theorem~\ref{thm:fpt} using the three phases.

\begin{proof}[Proof of Theorem~\ref{thm:fpt}]
If $K=0$, all values and payments vanish, so unit multipliers and a ranking by value suffice. For $K>0$, Lemma~\ref{lem:exist} guarantees a reduced equilibrium. Its value vector lies in a simplex of Lemma~\ref{lem:cover}, so Phase~II finds a feasible pair $(\alpha,w)$ by Lemma~\ref{lem:face-search}. In Phase~III we realize $V$ on legal rankings. By feasibility, each selected advertiser satisfies $P_i\le V_i$, with equality below the cap. Lemma~\ref{lem:compress} preserves these conditions in the full market.

Each outsider receives no clicks, so \eqref{eq:vcg} gives $0\le P_i\le\alpha_i V_i=0$. Thus $(\alpha,\pi)$ is an exact ABE-R.
\end{proof}

\section{Conclusion}\label{sec:conclusion}

Retailers use one bid multiplier per catalog to meet an ROI target. In VCG, each retailer pays for the clicks its rivals gain when we remove its catalog. We use prefix payments to encode circuit gates and prove $\PPAD$-hardness for exact computation. Combining membership and hardness, we prove that computing an $\eps$-approximate ABE-R is $\PPAD$-complete for every fixed rational $0<\eps<1$. For $K$ positive-click slots, we give an FPT algorithm that computes an exact equilibrium using at most $K$ catalogs and one outside bid.

To prove membership, we use the slack in the spending floor to estimate $\alpha_iP_i$ from above. Without this slack, even a slight overestimate can hide underspending below the cap. Is computing an exact ABE-R in VCG auctions $\mathsf{FIXP}$-complete, as it is in GSP auctions~\citep{exactauto}?

\section*{Impact Statement}
This work advances the theoretical understanding of equilibrium computation in autobidding auctions. Our results may help advertising platforms analyze the computational feasibility of different auction settings. The practical implications for advertiser welfare, market efficiency and fairness remain open for future investigation.

\section*{AI Disclosure Statement}
The ChatGPT-6.2-Sol model assisted us in developing and checking the catalog compression argument, the circuit reduction, and the bounds on multipliers and payments. It also assisted with literature searches, drafting, revision, figures, references, and consistency checks. The authors are responsible for the correctness and originality of the results, the accuracy of the references, and the final manuscript.

\bibliography{references}
\bibliographystyle{icml2027}

\newpage
\appendix
\onecolumn

\section{PPAD Membership}\label{app:estimate}

In Section~\ref{sec:membership} we reduce approximate ABE-R to a fixed-point problem. We prove that the assignment matrix yields a common lottery, construct the one-sided estimate used in the multiplier update and verify the spending bounds at a fixed point.

\subsection{Proof of Lemma~\ref{lem:assignment}}\label{app:assignment}

The circuit in Section~\ref{sec:assignment} uses bid amounts, but an equilibrium must specify a distribution over full rankings. We first verify that the circuit gives an optimal assignment at a fixed point, then recover the distribution from that assignment.

\begin{proof}
The constraint matrix in \eqref{eq:transport} is independent of $\alpha$. The right-hand sides and the objective coefficients $|b_g-p_t|$ are rational piecewise-linear functions of $\alpha$, since sorting uses minimum and maximum gates. A legal ranking assigns each bid in full to its own position, giving a feasible solution of cost zero. The row constraints imply $0\le x_{gt}\le A\max_g v_g$. Thus the feasible region is nonempty and bounded, and the linear-OPT construction of \citet{frhh} yields an optimal matrix $X$ at a fixed point.

At any optimum, $x_{gt}>0$ implies $b_g=p_t$. Since all bids are positive, the entries $a_{gt}=x_{gt}/b_g$ satisfy
\[
 \sum_t a_{gt}=\frac{\sum_t x_{gt}}{b_g}=1,\qquad
 \sum_g a_{gt}=\frac{\sum_g x_{gt}}{p_t}=1.
\]
The second equality uses the same divisor $p_t$ for every positive entry in column $t$. By Birkhoff's theorem~\citep{birkhoff}, $(a_{gt})$ is a convex combination of permutation matrices. Every permutation of positive weight uses only matching bids and hence gives a legal ranking. Under this lottery, advertiser $i$ has scaled value
\[
 \alpha_i V_i=\sum_{g:o(g)=i}\sum_t c_t b_g a_{gt}
             =\sum_{g:o(g)=i}\sum_t c_t x_{gt}.
\]
Equation~\eqref{eq:vcg} now gives \eqref{eq:optpay} for all advertisers under the same lottery.

For rational input and a rational fixed point, the entries $a_{gt}$ are rational. To compute the convex combination, we start with $(a_{gt})$ as the residual matrix. While the common row and column sum $s$ is positive, any $k$ rows send mass $ks$ to columns of capacity $s$ each. They therefore have at least $k$ neighbors in the support, so Hall's theorem gives a perfect matching. We assign the corresponding ranking a probability equal to the smallest matched entry and subtract that amount from every matched entry.

Each step preserves equal row and column sums and removes at least one positive entry. After at most $m^2$ steps the matrix is zero and the probabilities sum to one. The product of the initial denominators is a common denominator throughout and has polynomial description length. Thus recovery takes polynomial time in the combined size of the auction and the fixed point.
\end{proof}

\subsection{Proof of Lemma~\ref{lem:product}}\label{app:product}

Section~\ref{sec:scaled} requires a relative error bound even when the payment approaches zero. We normalize the payment and use the change in the interpolation error over an interval whose length equals the normalized payment.

\begin{proof}
We set $x=\alpha_i/A$ and $y=P_i/U$, so $1/A\le x\le1$ and $0\le y\le1$. We first construct an upper estimate of $xy$ and then multiply it by $AU$.

We choose the smallest positive integer $d$ with $h=2^{1-d}\le\eps/(8A)$. Let $S_d$ be the linear interpolant of $u^2$ on $[0,2]$ at grid spacing $h$. On a cell $[a,a+h]$, the error $E_d(u)=S_d(u)-u^2$ equals $(u-a)(a+h-u)$. Its derivative has absolute value at most $h$ inside each cell. Hence $E_d$ is $h$-Lipschitz and $E_d(0)=0$. Put
\[
 T(x,y)=\tfrac12\bigl(S_d(x+y)-S_d(x)-S_d(y)\bigr).
\]
Both $E_d(x+y)-E_d(x)$ and $E_d(y)-E_d(0)$ have absolute value at most $hy$, so $|T(x,y)-xy|\le hy$. Setting $T^+(x,y)=T(x,y)+hy$ gives
\[
 xy\le T^+(x,y)\le xy+2hy\le(1+\eps/4)xy,
\]
where the last inequality uses $x\ge1/A$. Thus $\widetilde T_i=AU T^+(x,y)$ satisfies the stated bounds, including when $P_i=0$.

To implement $S_d$ without listing its grid points, we use the dyadic tent construction of \citet{yarotsky}. For $s\in[0,1]$, let $g(s)=2\min\{s,1-s\}$ and write $g^{\circ j}$ for its $j$-fold iterate. Then
\[
 S_d(u)=4\left(\frac u2-\sum_{j=1}^d4^{-j}g^{\circ j}(u/2)\right).
\]
At each refinement the new term corrects the midpoint of every old interval and vanishes at its endpoints. This proves the formula by induction. Computing each iterate from its predecessor uses $O(d)$ gates in total. The normalization and rescaling use rational constants of polynomial description size, and $d=O(1+\log A+\log(1/\eps))$.
\end{proof}

\subsection{Proof of Lemma~\ref{lem:update}}\label{app:lottery}

The multiplier update~\eqref{eq:multiplier-update} in Section~\ref{sec:fixed-point} projects onto $[1,A]$. At either endpoint the projection can cancel a nonzero adjustment, so we check the two directions of adjustment separately.

\begin{proof}
If $\alpha_i>1$, the multiplier can decrease, so the fixed-point equation gives $z_i\ge\widetilde T_i\ge\alpha_i P_i$. Dividing by $\alpha_i$ gives $P_i\le V_i$. If $\alpha_i=1$, the assumed payment bound gives $P_i\le z_i=V_i$.

If $\alpha_i<A$, the multiplier can increase, so $z_i\le\widetilde T_i\le(1+\eps/4)\alpha_iP_i$. Hence $P_i\ge V_i/(1+\eps/4)\ge(1-\eps)V_i$.
\end{proof}

\section{PPAD-Hardness}\label{app:auction}

We construct the auction of Sections~\ref{sec:vcg-construction} and~\ref{sec:combine-gates}, prove that it implements the rule in Section~\ref{sec:gate-encoding}, and verify the complexity bounds of Section~\ref{sec:hardness-proof}.

\subsection{Proof of Lemma~\ref{lem:decode}}\label{app:gate-encoding}

We verify that the encoding rule~\eqref{eq:force} in Section~\ref{sec:gate-encoding} enforces the constraints of NOT, NOR and NPURIFY.

\begin{proof}
For NOT and NOR, all-zero inputs give $S_{\mathrm{in}}\le2\beta_{\mathrm{low}}<\mu^2$, forcing $1$. Any input equal to $1$ gives $S_{\mathrm{in}}\ge1>\mu$, forcing $0$.

For NPURIFY, $\beta_{\mathrm{in}}\ge\mu$ forces the first output to $0$, and $\beta_{\mathrm{in}}\le\mu$ forces the second to $1$. Thus at least one is pure. If $\beta_{\mathrm{in}}\le\beta_{\mathrm{low}}$, both are $1$. If $\beta_{\mathrm{in}}=1$, both are $0$.
\end{proof}

\subsection{Proof of Lemma~\ref{lem:prefix}}\label{app:prefix}

In Section~\ref{sec:vcg-construction} we price a signal by increasing the CTRs of a prefix. We compute the resulting change in the VCG payment for a fixed legal ranking, using unnormalized CTRs as in Appendix~\ref{app:products}.

\begin{proof}
Suppose advertiser $i$ occupies $z$ slots in the prefix. The CTR increment gives each rival product already in the prefix $\Delta$ extra clicks both before and after removing $i$'s catalog. These contributions cancel. The rival products with the $z$ highest bids outside the prefix fill the vacancies, with a zero for each unfilled slot. The increase in rivals' reported welfare due to removal therefore grows by $\Delta$ times the sum of the replacement bids. By \eqref{eq:vcg}, this is the increase in $i$'s payment. Ties do not affect the sum.
\end{proof}

The same bid order maximizes reported welfare for every prefix, both before and after removal. Thus the contributions add over prefixes. In particular, setting $c_{m+1}=0$ and giving prefix $p$ increment $c_p-c_{p+1}$ recovers the CTR $c_t$ at each slot $t$. The full prefix has no replacements, so its common CTR adds value without affecting payments.

\subsection{From Circuit Gates to Advertiser Rows}\label{app:rows}

The construction in Section~\ref{sec:combine-gates} requires distinct senders and receivers. Removing the receiver's catalog must leave the sender's products available as replacements, even on a self-loop.

\para{Copying Inputs.} At each input port of an original gate, we insert two private NOT gates in series. For a pure input, the first gate complements the input and the second restores it. For an impure input, NOT imposes no output constraint, and NOR can require an output only if its other input is a pure $1$, which is copied exactly. The two outputs of NPURIFY read the same copy, so at least one output is pure regardless of that copy's value. Thus every solution of the enlarged circuit restricts to a solution of the original circuit.

\para{Ordering Rows.} We group each original gate with the NOT gates at its input ports and assign one row to each output, including the new outputs. Each group contains at most two original outputs and at most four new ones. We arrange the groups in reverse gate order and number the $N$ rows consecutively from zero, in any order within each group. Each row reads at most two inputs. When the output is row $i$, write $\beta_i,x_i,\gamma_i,T_i$ for its signal $\beta_{\mathrm{out}}$, represented value $x_{\mathrm{out}}$, threshold $\gamma_{\mathrm{out}}$ and payment scale $T_{\mathrm{out}}$. Write $S_i$ for its input sum $S_{\mathrm{in}}$.

Suppose row $r$ reads row $i$ with $r<i$. Within one group we have $i-r\le5$. Across groups the read corresponds to a forward wire in the original order. Its span is at most five, so the two rows lie in at most six consecutive groups. Hence $i-r\le 6\cdot6-1=35$, and we use $d=40$ throughout. Reads with $r>i$ need no span bound because $T_r$ decreases geometrically with $r$.

\subsection{From Advertiser Rows to a VCG Auction}\label{app:products}

To implement the layers in Sections~\ref{sec:vcg-construction} and~\ref{sec:combine-gates}, we specify their products, bids and CTR increments. We use unnormalized CTRs throughout the payment calculations, since normalization scales all values and payments equally.

\para{Payment Scales.} Recall that $\rho=1-\eps$, $\mu=\rho/4$ and $\beta_{\mathrm{low}}=\mu^2/8$. Row $i$ has threshold $\gamma_i$ and base value $B_i$ in units of the unnormalized CTRs. We choose a relative error allowance $\tau$ and a ratio $\theta$ between successive payment scales. Set
\begin{equation}\label{eq:logical}
\left\{
\begin{aligned}
 &\tau=\rho^2/65536,\qquad \theta=\tau/32,\\
 &T_i=\theta^i,\qquad B_i=\gamma_i T_i/2 .
\end{aligned}
\right.
\end{equation}
The input charge $S_iT_i$ is at most $\rho B_i/2$ when $S_i\le\mu\gamma_i$, and at least $2B_i$ when $S_i\ge\gamma_i$.

\para{Order of the Layers.} We partition the rows into consecutive batches of $Q=4d+4$ rows and process the batches in increasing order. Within each batch, reads precede upper tests. We give input port $c\in\{1,2\}$ of row $r$ the index
\[
 j=2\bigl(Q-1-(r\bmod Q)\bigr)+c .
\]
By increasing $j$, we process reads in decreasing row order. We then process tests in increasing row order. The same rule applies to a short final batch, skipping unused indices. Index the $H$ layers by $h$ in construction order, starting at zero. There are at most $3N$ layers.

\para{Multiplicities and Bid Levels.} For input index $j$, we use $\nu_j$ copies of the input bid and $k$ receiver bid levels. The growth factor $R$ makes $\nu_j$ large relative to earlier products. The bound $\Lambda$ controls relevant row-scale ratios, and $\xi$ limits local errors. The largest receiver nominal value at layer scale one is $D_{\max}$, and $a$ is the lower cutoff for signals. Set
\begin{equation}\label{eq:layers}
\left\{
\begin{aligned}
 &\Lambda=\theta^{-2Q},\quad \xi=\frac{\tau}{100Q\Lambda},\quad
 k=\lceil4/\xi\rceil,\quad R=\lceil16Q/\xi\rceil+2,\\
 &\nu_j=kR^j\ (1\le j\le2Q),\quad D_{\max}=2^k/\beta_{\mathrm{low}},\quad
 a=\min\{\beta_{\mathrm{low}}/8,\xi/(4D_{\max})\}.
\end{aligned}
\right.
\end{equation}
Let $\mathcal R$ be the set of read layers, with input index $j(h)$ at layer $h$. The row advertisers own $N_{\mathrm{read}}=2\sum_{h\in\mathcal R}\nu_{j(h)}$ read products in total. Each row owns $N_{\mathrm{test}}=\lceil2(N_{\mathrm{read}}+1)/\xi\rceil$ additional products in its upper test. Thus the row advertisers own $N_{\mathrm{real}}=N_{\mathrm{read}}+NN_{\mathrm{test}}$ products. One further advertiser, the \emph{guard}, owns
\[
 N_{\mathrm{back}}=N_{\mathrm{real}}+N_{\mathrm{test}}+\nu_{2Q}+5
\]
backup products in every layer. Let $e=\min\{a/8,\xi/(4N_{\mathrm{test}})\}$, $b=e/(4D_{\max})$, and $s_h=b^h$. Here $s_h$ is $s_{\mathrm{layer}}$ for layer $h$, while $T_r$ is the payment scale of the receiving row $r$.

For advertiser $i$ (including the guard $*$), write $t_i$ for its catalog factor $t_{\mathrm{cat}}$. Each product $g$ has a nominal value $w_g$, giving value per click $v_g=t_iw_g$ and bid $\beta_iw_g$, where $\beta_i=t_i\alpha_i$. A signal product has nominal value $s_h$. The guard also owns a leading product and a final product used to set the cap. At layer $h$, the $O_h$ \emph{old products} consist of the leading product and all products in earlier layers, including backups.

\para{Products in a Read Layer.} At layer $h$, row $r$ reads row $u$ at input index $j=j(h)$. Thus $\beta_{\mathrm{in}}=\beta_u$ and $\beta_{\mathrm{out}}=\beta_r$. For this layer abbreviate the copy count $n_{\mathrm{sig}}=\nu_j$ by $\nu$ and the scale $s_h$ by $s$. Advertiser $u$ owns $\nu$ signal products of nominal value $s$. Advertiser $r$ owns $\nu/k$ products at each level $v$ from zero to $k-1$, with nominal value $(2/\beta_{\mathrm{low}})2^v s$. The guard's $N_{\mathrm{back}}$ products have nominal value $es$. Add click increment $\Delta_h=T_r/(\nu s)$ to the first $p_h=O_h+\nu$ positions.

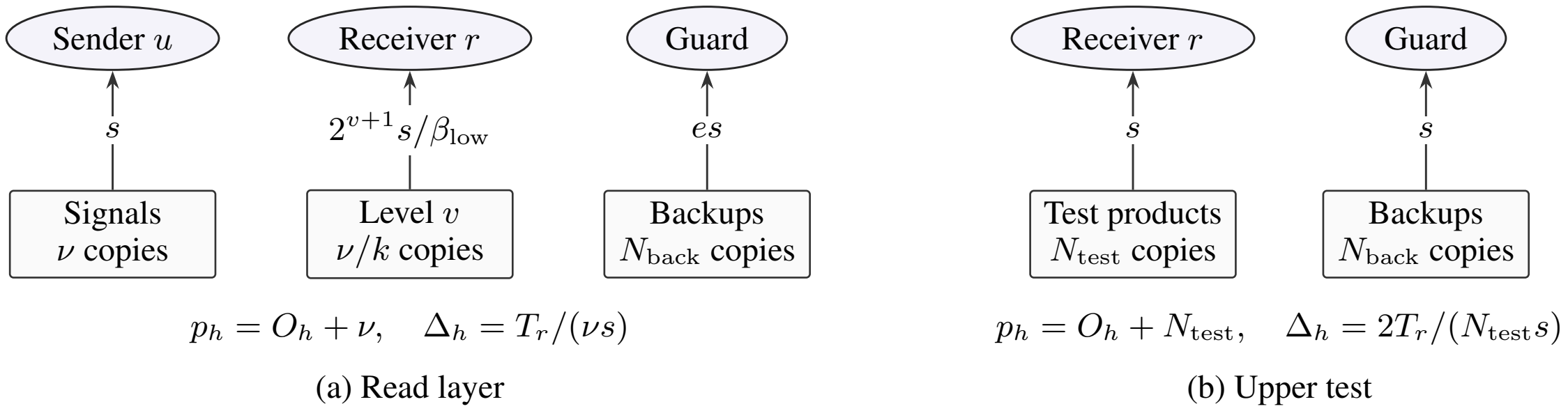
\begin{figure}[htbp]
\centering
\begin{tikzpicture}[font=\small]
  \begin{scope}[xshift=-3.55cm]
    \node[vcg advertiser] (read-u) at (-2.82,1.86) {Sender $u$};
    \node[vcg advertiser] (read-r) at (0,1.86) {Receiver $r$};
    \node[vcg advertiser] (read-g) at (2.82,1.86) {Guard};
    \node[vcg products] (signal) at (-2.82,0) {Signals\\$\nu$ copies};
    \node[vcg products] (level)  at (0,0) {Level $v$\\$\nu/k$ copies};
    \node[vcg products] (back)   at (2.82,0) {Backups\\$N_{\mathrm{back}}$ copies};
    \draw[vcg owns] (signal.north) -- node[vcg amount] {$s$} (read-u.south);
    \draw[vcg owns] (level.north)  -- node[vcg amount] {$2^{v+1}s/\beta_{\mathrm{low}}$} (read-r.south);
    \draw[vcg owns] (back.north)   -- node[vcg amount] {$es$} (read-g.south);
    \node at (0,-0.89) {$p_h=O_h+\nu,\quad \Delta_h=T_r/(\nu s)$};
    \node at (0,-1.48) {(a) Read layer};
  \end{scope}
  \begin{scope}[xshift=4.70cm]
    \node[vcg advertiser] (test-r) at (-1.39,1.86) {Receiver $r$};
    \node[vcg advertiser] (test-g) at ( 1.39,1.86) {Guard};
    \node[vcg products] (test)   at (-1.39,0) {Test products\\$N_{\mathrm{test}}$ copies};
    \node[vcg products] (backup) at ( 1.39,0) {Backups\\$N_{\mathrm{back}}$ copies};
    \draw[vcg owns] (test.north)   -- node[vcg amount] {$s$} (test-r.south);
    \draw[vcg owns] (backup.north) -- node[vcg amount] {$s$} (test-g.south);
    \node at (0,-0.89) {$p_h=O_h+N_{\mathrm{test}},\quad \Delta_h=2T_r/(N_{\mathrm{test}}s)$};
    \node at (0,-1.48) {(b) Upper test};
  \end{scope}
\end{tikzpicture}
\caption{Products and nominal values in a read and an upper test, with $s=s_h$. The read has $\nu/k$ receiver products at each level $v$ from zero to $k-1$. The same guard supplies the backups in both layers.}
\label{fig:vcg-layers}
\end{figure}

\para{Products in an Upper Test.} In row $r$'s upper test at layer $h$, advertiser $r$ owns $N_{\mathrm{test}}$ products of nominal value $s_h$, and the guard's $N_{\mathrm{back}}$ backups have that same value. Add increment $\Delta_h=2T_r/(N_{\mathrm{test}}s_h)$ to the first $p_h=O_h+N_{\mathrm{test}}$ positions. The prefixes increase strictly along the order of the layers. The largest nominal value of any product in the next layer is at most $D_{\max}b s_h=e s_h/4$. Figure~\ref{fig:vcg-layers} gives the product counts and values for one read and one upper test.

\para{True Values and the Guard.} We choose the catalog factors so that the base rate alone gives each row $i$ value $B_i$. Let $W_i^0$ be the sum of its nominal values, $d_i=B_i/W_i^0$, $d_*=\tfrac12\min_i d_i$, and $\Delta=\sum_h\Delta_h$. To make the guard's spending floor exceed any payment it could incur below the cap, give it a leading product of nominal value
\[
 \Gamma=1+D_{\max}+\frac{2\Delta}{\rho d_*}\sum_i (d_i/d_*)W_i^0 .
\]
Let $W_*^0$ be its nominal total before the final product is added, and $C=\sum_iB_i+d_*W_*^0$. Set $c_0$ to one plus the maximum of
\[
 4d_*,\qquad \max_i d_i/a,\qquad \Delta/\tau,\qquad
 20C/(e s_{H-1}) .
\]
Set $t_i=d_i/c_0$ for every row and $t_*=d_*/c_0$ for the guard. The final guard product has nominal value $\delta=(C/c_0)/(1-2t_*)$. We create one slot per product and assign slot $p$ the unnormalized CTR $c_0+\sum_{h:p\le p_h}\Delta_h$. We then divide all CTRs by $c_0+\Delta$. We use the unnormalized rates in the payment and value estimates below since this does not affect either spending test.

\subsection{Proofs of Lemma~\ref{lem:read} and Proposition~\ref{prop:row}}\label{app:rows-proof}

In Section~\ref{sec:combine-gates}, Lemma~\ref{lem:read} bounds the charges from one read. To sum these charges for Proposition~\ref{prop:row}, we keep the sharper bounds from its proof. Our goal is to show that every row in equilibrium satisfies
\begin{equation}\label{eq:row}
\left\{
\begin{aligned}
&B_i\le V_i\le(1+\tau)B_i,\\
&P_i/T_i\le S_i+2\tau &&\text{if }\beta_i<1,\\
&P_i/T_i\ge S_i &&\text{if }\beta_i>\beta_{\mathrm{low}} .
\end{aligned}
\right.
\end{equation}
The payment bounds require the layers to appear in the intended order. We first bound the multipliers without assuming this order, then use the resulting separation to price each read.

\para{Multiplier Bounds and Bid Order.} Lemma~\ref{lem:cap} forces the guard to its cap so that its backup bids bound the row multipliers.

\begin{lemma}[Calibration and the upper bound]\label{lem:cap}
The canonical cap is $A=1/t_*$ and $B_i\le V_i\le(1+\tau)B_i$ for each row $i$. Every solution satisfies $\beta_*=1$, $\beta_i\le1<t_iA$, and $P_i\ge\rho V_i$ for all rows.
\end{lemma}
\begin{proof}
The sum of actual values before adding the last guard product is $C/c_0$. By the choice of $c_0$, we have $t_*<1/4$ and $\delta<e s_{H-1}/10$. The last product's value $t_*\delta$ is therefore the unique minimum. All other nominal values are at least $e s_{H-1}$ and their catalog factors are at least $t_*$. Consequently
\[
 1+\frac{C/c_0+t_*\delta}{t_*\delta}=\frac1{t_*}.
\]
At the cap, row $i$ would have signal $d_i/d_*\ge2$. Its base-rate value is $c_0t_iW_i^0=B_i$, and the extra clicks give it at most $\Delta t_iW_i^0\le\tau B_i$ additional value in any ranking.

The guard's base-rate value is at least $d_*\Gamma$. For a unit CTR increment on any prefix, its payment is at most the sum of all bids of other advertisers, by Lemma~\ref{lem:prefix}. Even at their original caps these bids sum to at most $\sum_i(d_i/d_*)W_i^0$. Summing over the increments gives $P_*\le\Delta\sum_i(d_i/d_*)W_i^0<\rho d_*\Gamma\le\rho V_*$. Therefore the guard takes its original cap, giving $\beta_*=1$.

With the guard fixed, suppose some signal exceeds one and choose a row advertiser $i$ with maximum $\beta_i$. In its own test all $N_{\mathrm{test}}$ test products beat the current guard and every later product. All row signals are at most $\beta_i$, and later nominal values are strictly below $s_h$. All test products must be selected since there are only $O_h$ old products. After removing advertiser $i$, the old guard products still bid above $s_h$. The $N_{\mathrm{back}}$ current backups cover all old products of row advertisers and the $N_{\mathrm{test}}$ test positions, so at least $p_h$ remaining bids are at least $s_h$. If $i$ held $z$ positions, at most $p_h-z$ of these rival bids were already selected. Thus at least $z$ losing rivals bid at least $s_h$, enough to fill every vacancy at that price or higher. This prefix charges $i$ at least $2T_i>(1+\tau)B_i$, a contradiction. Thus $\beta_i\le1<t_i A$ for every row, so the spending floor applies to all row advertisers.
\end{proof}

We now have an upper bound on every multiplier. To derive a lower bound from the spending floor, we must control payments even when earlier products fall below the current layer. Lemma~\ref{lem:history} bounds these payments by counting vacancies, as shown in Appendix~\ref{app:history}.

\begin{lemma}[Payments before separation]\label{lem:history}
Assume $\beta_*=1$ and $\beta_i\le1$ for all rows. In every legal ranking, each row advertiser $i$ satisfies the following bounds.
\begin{enumerate}
\item Rows $r>i$ charge $i$ less than $\tau T_i$ in total.
\item For $r\le i$, only $i$'s batch and its predecessor can charge $i$, over at most $6Q$ layers with $T_r\le\Lambda T_i$. At any such read of index $j$, $i$ owns at most $\xi \nu_j$ old products.
\item Test $r$ charges $i$ at most $\xi T_r$ if $r<i$, or if $r=i$ and $\beta_i<1$.
\end{enumerate}
\end{lemma}
In Lemma~\ref{lem:floor} we combine the payment bounds of Lemma~\ref{lem:history} with the spending floor of Lemma~\ref{lem:cap} to rule out $\beta_i<a$ and establish the layer order.

\begin{lemma}[Separation]\label{lem:floor}
At every solution, $a\le\beta_i\le1$ for each row $i$. Each read selects all old products and fills its $\nu_j$ remaining slots from the sender and receiver.
\end{lemma}
\begin{proof}
Suppose $\beta_i<a$. Fix a read of row $r\le i$ with index $j$. By Lemma~\ref{lem:history}, at most $\xi \nu_j$ old products of $i$ can be selected. At most $\nu_j$ current products belong to $i$ because the sender and receiver are distinct. Only old products and the $\nu_j$ current receiver products can bid above $s_h$, so the highest losing bid is at most $s_h$. If any current product of $i$ wins, all losing bids are also at most $aD_{\max}s_h$. Charging at most $s_h$ per old vacancy and $aD_{\max}s_h$ per current vacancy bounds the prefix contribution by
\[
  (\xi \nu_j+\nu_j a D_{\max})s_h\Delta_h\le 2\xi T_r .
\]
All other charges are bounded by Lemma~\ref{lem:history}, so
\[
 P_i\le(12Q\Lambda\xi+\tau)T_i<2\tau T_i<\rho B_i\le\rho V_i .
\]
This contradicts the spending floor in Lemma~\ref{lem:cap}, proving the lower bound. With $\beta_i\ge a$, the least bid in a layer is at least $e s_h$ and the greatest nominal value in the next layer is at most $e s_h/4$. The guard's leading bid $\Gamma$ exceeds $D_{\max}$, and its final bid $\delta$ is below $es_{H-1}$. Thus the leading product precedes all layers, the layers occur in order, and the final product follows them. In a read layer, both the sender and the receiver outbid the backups.
\end{proof}

\para{Payment Bounds for Each Row.} With the layer order from Lemma~\ref{lem:floor}, we now apply Lemma~\ref{lem:prefix} to a single read. We bound the charges for each legal ranking, including the cost of replacing earlier products.

\begin{proof}[Proof of Lemma~\ref{lem:read}]
Fix a read in layer $h$ of row $r$ with sender $u$ and input index $j$. Thus $T_{\mathrm{out}}=T_r$, $\beta_{\mathrm{in}}=\beta_u$ and $\beta_{\mathrm{out}}=\beta_r$. Write $\nu=\nu_j$ and $s=s_h$. After the old products, the $\nu$ remaining positions contain only receiver and signal products. When the sender is removed, the available replacements are losing receiver products and products bidding at most $es$. If a receiver product loses, some signal wins at bid $\beta_u s$, so each losing receiver bid is at most $\beta_u s$. Counting the highest losing level in full, even at a tie, and summing over all lower levels bounds the total by $(\nu/k)\beta_u s\sum_{v\ge0}2^{-v}=2(\nu/k)\beta_u s$. There are at most $N_{\mathrm{read}}+N_{\mathrm{test}}\le2N_{\mathrm{test}}$ sender positions to replace, including old ones. Since $\beta_u \le1$ and $2N_{\mathrm{test}}e\le\xi/2$, the sender pays at most $[2(\nu/k)\beta_u+2N_{\mathrm{test}}e]s\Delta_h\le(2/k+\xi)T_r$.

When the receiver is removed, at most $\nu$ signals at bid $\beta_u s$ are available as replacements, and all other replacements bid at most $es$. There are at most $2N_{\mathrm{test}}$ vacancies, so the charge is at most $(\nu \beta_u+2N_{\mathrm{test}}e)s\Delta_h\le(\beta_u+\xi)T_r$. If $\beta_r>\beta_{\mathrm{low}}$, every receiver product bids more than $2s$ and all $\nu$ win. The $\nu$ signals are then all available as replacements, giving the lower bound.

Any other row advertiser $i$ wins only old positions. For $r\le i$ their number is at most $\xi \nu$ by Lemma~\ref{lem:history}, and each replacement bid is at most $s$. Thus this read charges $i$ at most $\xi\nu s\Delta_h=\xi T_r$.

Finally, \eqref{eq:layers} gives $2/k\le\xi/2$ and $\xi=\tau/(100Q\Lambda)$ with $Q,\Lambda\ge1$. Hence $2/k+\xi\le3\xi/2<\tau$. The sender and receiver bounds imply the lemma for each legal ranking and therefore also in expectation.
\end{proof}

\begin{proof}[Proof of Proposition~\ref{prop:row}]
Lemma~\ref{lem:cap} gives the cap and value bounds. Fix the equilibrium multipliers and any legal ranking. For the upper bound, suppose $\beta_i<1$. Add the bounds for $i$'s own reads, obtaining the input terms $S_iT_i$. At any layer of row $r\le i$, the remaining charge, beyond those input terms, is at most $2\xi T_r$. For a read, the proof of Lemma~\ref{lem:read} bounds the sender charge by $(2/k+\xi)T_r\le2\xi T_r$, the excess over the input term for the receiver by $\xi T_r$, and the charge to any other such row by $\xi T_r$. For a test use Lemma~\ref{lem:history}. At most $6Q$ such layers contribute, with $T_r\le\Lambda T_i$. Their errors sum to at most $12Q\Lambda\xi T_i<\tau T_i$. Rows $r>i$ contribute less than $\tau T_i$. For the lower bound, suppose $\beta_i>\beta_{\mathrm{low}}$. The same reads contribute at least $S_iT_i$ and all other charges are nonnegative. These bounds hold for each ranking and hence give \eqref{eq:row} under any common legal lottery.

By Lemma~\ref{lem:cap}, $0<\beta_i\le1<t_i A$, so $\rho V_i\le P_i\le V_i$. If $S_i\le\mu\gamma_i$ and $\beta_i<1$, then
\[
 P_i\le(\mu\gamma_i+2\tau)T_i<2\mu\gamma_i T_i=\rho B_i\le\rho V_i,
\]
since $2\tau<\mu^2\le\mu\gamma_i$. Hence $\beta_i=1$ and $x_i=1$. If $S_i\ge\gamma_i$ and $\beta_i>\beta_{\mathrm{low}}$, then
\[
 P_i\ge\gamma_iT_i=2B_i>(1+\tau)B_i\ge V_i .
\]
Hence $\beta_i\le\beta_{\mathrm{low}}$ and $x_i=0$. This proves \eqref{eq:force}.
\end{proof}

\subsection{Proof of Lemma~\ref{lem:history}}\label{app:history}

Section~\ref{sec:combine-gates} uses this lemma to control the cost of earlier vacancies before the layer order is known. These bounds let us apply the spending floor in Appendix~\ref{app:rows-proof} to establish separation.

\begin{proof}
Fix a legal ranking with $\beta_*=1$ and $\beta_i\le1$ for every row $i$. We bound payments from rows $r>i$ by their scales and those from rows $r\le i$ by counting old products.

\para{The Largest Losing and Smallest Winning Bids.} In a read layer of size $\nu=\nu_j$ and scale $s=s_h$, only old products and current receiver products can bid above $s$. There are at most $O_h+\nu$ such products. In an upper test the highest losing bid is likewise at most $s$. There are at least $p_h$ guard bids at or above $es$ in a read and at or above $s$ in a test. Indeed the old guard products exceed $s$, and the $N_{\mathrm{back}}$ current guard products cover all old products of row advertisers and the additional places. Since every later product bids at most $es/4$ and the guard's final product bids less than $e s_{H-1}/10$, later products never enter the prefix.

\para{Charges from Later Rows.} For a row $r>i$, a read has at most $O_h+2\nu$ products bidding strictly more than $es$. If any such product loses, all $O_h+\nu$ winners bid strictly above $es$, leaving at most $\nu$ such losers. Each losing bid is at most $s$, regardless of which old products won. Removing any row advertiser creates at most $N_{\mathrm{test}}+N_{\mathrm{read}}\le2N_{\mathrm{test}}$ vacancies. The charge for filling these vacancies is therefore bounded by
\[
 (\nu+2N_{\mathrm{test}}e)s\,\Delta_h\le2T_r .
\]
At a test each replacement costs at most $s$, giving a bound of $2N_{\mathrm{test}}s\,\Delta_h=4T_r$. Each row has at most two reads and one test. For row advertiser $i$, all layers with $r>i$ contribute at most
\[
 8\sum_{r>i}T_r\le\frac{8\theta}{1-\theta}T_i<\tau T_i.
\]
The sum is indexed by row number, independently of the order of reads within a batch.

\para{Counting Old Products.} We now bound the number of old products for $r\le i$. If a row $r<i$ reads $i$, then $i-r\le d$. Advertiser $i$ owns receiver products and test products only in its own row. Thus before the batch immediately preceding $i$'s batch there are no products of $i$. By the exclusion of future products, such prefixes charge it zero. In the remaining two batches there are at most $6Q$ layers, and the difference of row numbers is less than $2Q$, ensuring $T_r\le\Lambda T_i$.

Let $K_{\mathrm{old}}(i,h)$ count the old products of $i$ at a relevant read layer $h$ of index $j$. We first count products in the batch of $h$. Earlier reads there account for at most $2\sum_{v<j}\nu_v$ products of row advertisers in total. All tests in this batch follow the reads.

We next count products carried over from an earlier batch. Suppose $h$ lies in the batch of $i$ and the preceding batch contains products of $i$. These must be signals in its last $d$ rows, with indices at most $2d$. The span bound then gives $i\bmod Q<d$, so any read in its own batch with $r\le i$ has $j\ge 2(Q-d)+1>2d$. The same indices apply in a short final batch. The previous batch therefore adds at most another $2\sum_{v<j}\nu_v$ products of $i$. If the read is itself in the preceding batch, no still earlier batch can contain a product of $i$. Hence
\[
 K_{\mathrm{old}}(i,h)\le4\sum_{v<j}\nu_v
     \le \frac{4}{R-1}\nu_j\le\xi \nu_j .
\]

\para{Upper Tests.} At a test $r<i$, advertiser $i$'s own test is physically later, because tests are ordered by increasing row within each batch. At its own test with $\beta_i<1$, its test products lose to enough guard products bidding at least $s_h$. In both cases the only winners of $i$ come from its at most $N_{\mathrm{read}}$ read products. The highest losing bid is at most $s_h$, so catalog removal costs at most
\[
 N_{\mathrm{read}}s_h\Delta_h=(2N_{\mathrm{read}}/N_{\mathrm{test}})T_r\le\xi T_r .
\]
\end{proof}

\subsection{Proof of Lemma~\ref{lem:auction-size}}\label{app:size}

For Section~\ref{sec:hardness-proof}, we bound the size of the auction and the time to recover the circuit assignment.

\begin{proof}

By \eqref{eq:logical} and \eqref{eq:layers}, the parameters $Q,\Lambda,\xi,k,R,\nu_{2Q},D_{\max},a$ depend only on the fixed $\rho>0$. Since each original gate contributes at most six rows, $N$ is linear in the number of gates. There are $O_\rho(N)$ read products of row advertisers, $N_{\mathrm{test}}=O_\rho(N)$ test products for each, and $N_{\mathrm{back}}=O_\rho(N^2)$ backups per layer. Thus $O_\rho(N^3)$ products and positions can be written out explicitly. Since $1/e=O_\rho(N+1)$, the representations of $s_h$ and $T_r$ have sizes $O_\rho(N\log(N+1))$ and $O_\rho(N)$, respectively. The remaining parameters are obtained by a fixed number of stages of rational sums, products, comparisons and divisions. In each sum the product of the denominators gives a common denominator of polynomial size. This includes the leading product, base rate, final calibrating product and all normalized click rates.

To decode each signal, we compare $\beta_i=t_i\alpha_i$ with a threshold $b_0$ in $\{\beta_{\mathrm{low}},1\}$. For $\eps>0$ these comparisons are rational. For $\eps=0$, the output represents each multiplier as $\alpha_i=f_i(u)/g_i(u)$, where $f_i$ and $g_i$ are polynomials with explicit rational coefficients and $u$ is a common real root specified by an integer polynomial and a rational isolating interval. Since $g_i(u)\ne0$, $\beta_i-b_0$ has the sign of $(t_i f_i(u)-b_0g_i(u))g_i(u)$. Determining this sign at the isolated root $u$ takes polynomial time in the representation size~\citep{basu}. Once these comparisons are made, we read off the assignment in linear time and restrict it as in Appendix~\ref{app:rows}.
\end{proof}

\section{The FPT Algorithm with Few Slots}\label{app:recovery}

The algorithm in Section~\ref{sec:algorithm} searches a reduced market. We justify the reduction and show how to recover an exact equilibrium of the full market within the claimed running time.

\subsection{Proof of Lemma~\ref{lem:compress}}\label{app:compression}

The compression in Section~\ref{sec:compression} must preserve both the displayed products and the payments after omitted products are restored. We check the ranking before and after each catalog removal.

\begin{proof}
We insert the omitted products in bid order, giving priority at ties to products in the reduced market. We first consider the ranking before catalog removal. An omitted product of a selected advertiser has $K$ products of the same advertiser in the reduced market with bids at least as high. If outsiders exist, there are $K$ selected advertisers, each with at least one bid at or above $q$. Thus all displayed products come from the reduced market.

We next remove a selected advertiser. Each omitted product of a surviving selected advertiser still ranks behind its owner's top $K$ products. If outsiders exist, at least $K-1$ bids in the reduced market are at least $q$, so one copy of $q$ suffices for $H_i$. Unfilled slots contribute zero. Thus $W$, $H_i$ and $V_i$ in \eqref{eq:vcg} are preserved. Removing an undisplayed outsider leaves welfare unchanged, so the outsider pays zero.
\end{proof}

\subsection{Proof of Lemma~\ref{lem:exist}}\label{app:exist}

In Section~\ref{sec:compression}, the outside bid $q$ affects payments without competing for a slot. We keep $q$ fixed and prove existence by varying the selected multipliers and the common lottery together.

\begin{proof}
Consider the compact convex set $[1,A]^r\times\mathcal D$, with $\mathcal D$ the simplex of distributions on all permutations of the products in the reduced market. For every lottery in $\mathcal D$, we compute values from the assigned slots. To extend payments continuously, we subtract the other advertisers' expected reported welfare in these slots from the counterfactual optimum $H_i$. We update the $i$th multiplier to $\clip_{[1,A]}(\alpha_i+V_i-P_i)$. For the distribution update, we allow all lotteries supported on rankings legal for the current bids.

The resulting correspondence has nonempty compact convex values. Its graph is closed because every ranking with positive probability in the limit satisfies the limiting weak comparisons. Kakutani's theorem~\citep{kakutani} gives a fixed point. At this point the lottery is legal, and projection enforces zero surplus in the interior and nonnegative surplus at $A$. At $1$, projection gives $V_i\le P_i$, while Lemma~\ref{lem:compress} and \eqref{eq:vcg} give $P_i\le V_i$. Thus the equilibrium conditions hold at both endpoints as well.
\end{proof}

\subsection{Proof of Lemma~\ref{lem:cover}}\label{app:flags}

The search in Section~\ref{sec:tie-lottery} needs a small set of variables even when many rankings are legal. We describe the attainable values as a convex hull and use chains of faces to cover it by simplices.

\begin{proof}
Fix a rational representative $\bar\alpha\in F$. In coordinates $z_i=\bar\alpha_i V_i$, all vertices lie in $\sum_i z_i=W(\bar\alpha)$. At a tied bid $b$, assigning a slot of rate $c$ to advertiser $i$ adds $bc$ to $z_i$. For an objective vector $\lambda$ with one weight $\lambda_i$ per advertiser, sorting advertisers by decreasing weight maximizes $\lambda\cdot z$ at every tied level, by rearrangement. Thus every linear objective attains its maximum at a priority vector, proving the convex-hull claim. Dividing by $\bar\alpha_i$ recovers $V_i$, which for a fixed ranking is constant on $F$.

To enumerate the faces of this hull, let $P$ be the convex hull in the rescaled $z$-coordinates and let $\mathcal V$ denote the distinct priority vectors. The set $\mathcal V$ contains every vertex of $P$. For each ordered partition of the advertisers, take objective vectors whose coordinates are equal within each part and strictly decrease from one part to the next. A permutation refining the partition maximizes the objective on its entire closed cone. If another priority vector ties it at a relative interior point, their objective difference is a linear function, nonnegative on the cone and zero at that point. It is therefore identically zero on the cone. Hence all relative interior objectives expose the same face of $P$, and the normal fan of $P$ coarsens the braid fan~\citep{prw}.

\para{Enumerating Face Chains.} For each permutation of the $r$ advertisers, we start with one block per advertiser. We enumerate all ways to merge two adjacent blocks at each step until only one block remains. There are at most $r!(r-1)!$ such complete chains. At each step we choose an objective whose coordinates are equal within blocks and strictly decrease from one block to the next. We collect all vectors in $\mathcal V$ that maximize this objective and discard repeated occurrences of the same exposed face along the chain.

We show that this enumeration reaches every maximal chain of nonempty faces of $P$. Fix such a chain, ordered from largest to smallest. Its normal cones are nested from smallest to largest. Start with an exposing vector $x$ in the relative interior of the first normal cone. At the next cone choose $y$ in its relative interior. For any positive step size $\delta$, the vector $x+\delta y$ lies in the relative interior of the next cone. For sufficiently small $\delta$ its strict coordinate comparisons preserve those of $x$ and may split the ties. Repeating this step lifts the entire face chain to a chain of successive refinements of ordered partitions. Complete that chain by refining one boundary at a time and extending the refinements to a permutation. Additional intermediate cones expose nested faces, so they cannot insert a different face between consecutive members of a maximal face chain.

\para{From Chains to Simplices.} For each nonempty face, we average the distinct elements of $\mathcal V$ on that face. This point lies in its relative interior since every vertex appears with positive weight. The points associated to a maximal face chain span a simplex with at most $\dim P+1\le r$ vertices. To see that these simplices cover $P$, start at the chosen interior point of $P$. For any other point of $P$, extend the ray through it to the boundary. Repeat the ray construction in a face containing the boundary point. This induction gives convex coefficients along one face chain.

For each objective we scan at most $r!$ priority vectors. Rational linear programming gives a representative $\bar\alpha$ of size polynomial in $L$. Each priority vector also has polynomial size in $L$, since its entries are sums of rational products of values and rates. In value coordinates, the denominator of a mean of $d$ priority vectors divides $d$ times the product of all input value and rate denominators. Since $d\le r!$, each mean has polynomial description size in $L$ and comes with its explicit decomposition. Scanning at most $r$ faces per chain takes $(r+1)^{O(r)}\poly(L)$ time in total.
\end{proof}

\subsection{Proof of Lemma~\ref{lem:face-search}}\label{app:face-search}

Phase~II in Section~\ref{sec:tie-lottery} must include equilibria that require ties. We first enumerate bid faces of every dimension and then show how to test each simplex without introducing a variable for each ranking.

\begin{proof}
Algorithm~\ref{alg:search} reaches Phase~II only when $K>0$. Index the $r$ selected advertisers by $[r]$. Their catalogs in the reduced market contain at most $rK$ products. Comparing their bids with one another and with $q$, and including the boundaries of $[1,A]^r$, gives $O((K+1)^4)$ hyperplanes in $r$ dimensions. They determine at most $(K+1)^{O(r)}$ faces, including lower-dimensional ones.

We insert the hyperplanes one at a time. For each current face, we use linear programming to test the three possible signs of the next comparison. To test strict inequalities, we maximize a common slack bounded above by one and require a positive optimum. This gives a rational representative of each nonempty face. Keeping the equality cases includes ties and multipliers at either endpoint. The same face bound applies at every insertion, and each sign test takes polynomial time.

On each face $F$, the bid order is fixed up to ties both before and after removing any selected catalog. Thus $W$ and each $H_i$ are affine in the selected multipliers $\alpha$ on $F$. We compute $W$ from the selected products alone. For $H_i$, we remove catalog $i$ and include one copy of $q$, taking $q=0$ if there are no outsiders.

Lemma~\ref{lem:cover} gives a cover of the attainable expected value vectors on $F$. Fix one simplex with vertices $v^1,\ldots,v^s$, where $s\le r$. Write $V=\sum_{j=1}^s w_jv^j$ and let $D_i=V_i-P_i$ be the ROI surplus of selected advertiser $i$. By \eqref{eq:vcg}, the feasibility conditions in Section~\ref{sec:tie-lottery} are precisely
\begin{equation}\label{eq:system}
\left\{
\begin{aligned}
 &\alpha\in F,\qquad w_j\ge0\ (j\in[s]),\qquad \sum_{j=1}^s w_j=1,\\
 &D_i=W-H_i-(\alpha_i-1)V_i\ge0\qquad(i\in[r]),\\
 &D_i=0\qquad\text{for every }i\in[r]\text{ with }\alpha_i<A .
\end{aligned}
\right.
\end{equation}
The face fixes which multipliers lie below the cap. Substituting the affine expressions for $W,H_i$ and the linear expression for $V$ therefore gives $\poly(K)$ constraints of degree at most two in at most $2r$ variables. The coefficients have polynomial description size by Appendix~\ref{app:flags} and the formulas for $W$ and $H_i$. We use real-algebraic sampling~\citep{basu} to decide feasibility and find a feasible point if one exists, in $(K+1)^{O(K)}\poly(L)$ time.

By Lemma~\ref{lem:exist}, the reduced market admits an exact ABE-R. Fix such an equilibrium. Its multipliers lie on one of the enumerated faces, and Lemma~\ref{lem:cover} places its expected value vector in a simplex on that face. Its multipliers and the corresponding convex weights satisfy \eqref{eq:system}. Phase~II tests this simplex unless it finds a feasible pair earlier. In either case it passes the pair and the corresponding simplex to Phase~III.

There are at most $(K+1)^{O(r)}$ faces. For each face, the algorithm in Appendix~\ref{app:flags} constructs at most $r!(r-1)!$ simplices and their vertex decompositions in $(r+1)^{O(r)}\poly(L)$ time. Since $r\le K$, constructing all covers and testing all simplices takes $(K+1)^{O(K)}\poly(L)$ time.
\end{proof}

\subsection{Equilibrium Recovery and Running Time of Algorithm~\ref{alg:search}}\label{app:exact-search}

Section~\ref{sec:equilibrium-recovery} converts a feasible pair into an equilibrium of the full market. We give the probabilities explicitly and account for the cost of computing them.

\para{Recovering the Equilibrium.} Let $(\alpha,w)$ be the feasible pair from Phase~II. For each simplex vertex $v^j$, let $\lambda_{j\sigma}$ be the probability of priority ranking $\sigma$ in the decomposition from Appendix~\ref{app:flags}. We assign ranking $\sigma$ probability $\pi_\sigma=\sum_j w_j\lambda_{j\sigma}$. These probabilities sum to one and give expected values $\sum_j w_jv^j=V$. Every such ranking is legal on $F$. We set outside multipliers to one and extend each ranking by Lemma~\ref{lem:compress}, keeping its probability. The selected advertisers' values and payments stay the same, and the outsiders receive zero value and pay zero.

\para{Running Time.} For $K=0$, sorting by value suffices. For $K>0$, Phase~I takes polynomial time, and Lemma~\ref{lem:face-search} bounds Phase~II by $(K+1)^{O(K)}\poly(L)$. Phase~III scans the vertex decompositions from Appendix~\ref{app:flags}. The probabilities are rational linear combinations of the sampled weights and use the same algebraic representation. Computing them and extending the rankings take polynomial time in the input, sample and decomposition lengths. Thus Algorithm~\ref{alg:search} takes $(K+1)^{O(K)}\poly(L)$ time in total.

\end{document}